\documentclass[preprint,11pt,authoryear]{elsarticle}

\usepackage[margin=1in]{geometry}
\usepackage{microtype}
\usepackage{lineno}
\usepackage{booktabs}
\usepackage{tabularx}
\usepackage{threeparttable}
\usepackage{placeins}
\usepackage{graphicx}
\usepackage{xcolor}
\usepackage{amsmath}
\usepackage{hyperref}
\usepackage[nameinlink,noabbrev]{cleveref}
\usepackage{tikz}
\usetikzlibrary{arrows.meta,positioning,fit,shapes.geometric,decorations.pathmorphing}

\definecolor{bluebox}{HTML}{EAF2F8}
\definecolor{greenbox}{HTML}{EAF6EE}
\definecolor{goldbox}{HTML}{FFF4D6}
\definecolor{linegray}{HTML}{65737E}
\definecolor{measureorange}{HTML}{D97706}
\definecolor{testblue}{HTML}{2563A6}
\hypersetup{
  colorlinks=true,
  linkcolor=blue!45!black,
  citecolor=green!35!black,
  urlcolor=blue!55!black,
  pdftitle={Supervised Calibration of Microbiome Network Scores with Partial Experimental Measurements}
}

\begin{document}
\begin{frontmatter}
\title{Supervised Calibration of Microbiome Network Scores with Partial Experimental Measurements}
\author[nau]{Daniel Agyapong\corref{corresponding}}
\ead{da2343@nau.edu}
\cortext[corresponding]{Corresponding author.}
\address[nau]{School of Informatics, Computing, and Cyber Systems, Northern Arizona University, PO Box 5693, Flagstaff, AZ 86011, USA}

\begin{abstract}
Co-occurrence network interaction labels are extremely difficult to obtain due to its vast costs.
Typically, biologists would have to study say two organisms under controlled experimental conditions to obtain their interaction.
This limitation has motivated extensive research into algorithms for inferring microbial networks from abundance data.
With most of these algorithms being entirely unsupervised (due to lack of ground-truth labels) and using simulated data or network consistency to validate the accuracy of their inferred network.
These present a great challenge as to whether their inferred network corresponds to the real experimental interaction labels.
We propose LENS, Label-Enriched Network Scores, as a partial measurement procedure to help improve the accuracy of networks inferred especially in the rare case of existence of some ground truth labelled data.
LENS begins with the equal mean of score percentiles from some existing algorithms (PLNNetwork, Poisson neighborhood selection, and SparCC) and updates this reference through centred ridge logistic regression, with pair abundance features entering only when supported by the labels.
We evaluated the procedure with stratified five fold Cross-validation and nested measurement budgets.
Test pairs remained fixed across budgets, so each budget differed only in the interaction labels available for training.
With only 10 measured interaction labels, LENS achieved higher mean AUPRC and AUROC than OneNet (an unsupervised consensus method that combines multiple network estimators) in the butyrate assembly, Carlstr\"om, and Sch\"afer real systems that we tested.
Relative AUPRC gains ranged from 9.0\% to 39.9\%, suggesting that limited experimental measurements can improve interaction ranking.
\end{abstract}

\end{frontmatter}

\section{Introduction}

Microbial association networks are often inferred from abundance tables because experimentally testing all taxon pairs requires time, labor, and materials that increase quadratically with the number of taxa \citep{kehe2019screening}.
Existing literature reviews describe these networks as useful sources of biological hypotheses, while noting that the inferred associations depend on preprocessing, environmental variation, and the choice of estimator \citep{faust2012networks,rottjers2018hairballs,matchado2021network}.
Network estimators differ in their statistical assumptions and how they represent associations among taxa.
SparCC estimates marginal compositional association \citep{friedman2012sparcc}.
SPIEC-EASI estimates a sparse conditional dependence graph after a log ratio transformation \citep{kurtz2015spieceasi}.
PLNNetwork models counts through latent Gaussian variables \citep{chiquet2019pln}.
Poisson neighborhood selection fits a penalized count model for each taxon \citep{allen2013poisson,friedman2010glmnet}.
Differences in their statistical assumptions mean that these estimators can produce different scores and inferred networks even from the same abundance table.

Experimental screens assess how one organism affects another under controlled conditions, providing the ground-truth evidence that is different and better than how statistical associations are inferred from abundance data.
For example, researchers may grow two organisms together or measure how bacterial abundance changes when a strain is added to or removed from a community.
These changes can result from direct effects between two organisms or from responses mediated by other members of the community.
This implies that an association inferred from abundance data does not automatically mean that one organism affects another, because their abundances may also vary together in response to shared environmental conditions introduced by measuring relative abundance \citep{carr2019correlation}.

Most network methods choose graph sparsity without experimental labels because they are expensive to attain.
Sparse selection can discard useful ranking information, especially when the experimental truth is dense.
Consensus methods such as OneNet combine several estimators through stability and density alignment without using experimental outcomes \citep{champion2024onenet}.

This presents a huge gap in literature which we study with supervised calibration of unsupervised scores through LENS, Label-Enriched Network Scores.
LENS is organized around the amount of experimental evidence available in the target microbial system.
Before any interaction is measured, LENS ranks taxon pairs using the equal mean of score percentiles from PLNNetwork, Poisson neighborhood selection, and SparCC, which were selected to combine count models of conditional dependence with compositional marginal association in a small, interpretable reference ensemble.
A partial interaction screen can then update that ranking through a centred ridge model.
Strong regularization keeps predictions close to the reference ranking, while measured interactions allow the model to adjust the estimator weights and use additional information from pair abundance features.
If the screen contains too few examples from either class, LENS uses the reference score directly.
This design gives the same procedure a defined output from zero labels through larger measurement budgets.

In the evaluation, each outer fold reserves a fixed set of test pairs.
Nested training samples expose increasing numbers of interaction outcomes from the remaining pairs.  
The abundance table, unsupervised scores, and test pairs stay unchanged.
Performance changes can therefore be attributed to the added measurements.
LENS uses interaction measurements from the same microbial system in which predictions are made.

In this study, we address these two main research questions.
First, how many experimentally measured interactions are needed for LENS to improve prediction over unsupervised network estimators?
Second, does that improvement extend to pairs involving taxa with no measured interactions, or depend on measurements being distributed across the taxa of interest?

\subsection{Summary of contributions}

This study makes three contributions.
\begin{enumerate}
\item We introduce LENS, which combines network scores and pair abundance features through centred ridge logistic regression and retains a fixed reference ranking when either outcome class has too few measured pairs.
\item We evaluate how prediction changes as more interaction labels become available, keeping test pairs fixed across measurement budgets.
\item We compare distributed and restricted measurement designs across three experimental systems (butyrate assembly, Carlstr\"om, and Sch\"afer) to assess prediction for taxa without measured interactions.
\end{enumerate}

\section{Related work}

\begin{table}[t]
\centering
\caption{Comparison of LENS with related approaches.}
\label{tab:related-approaches}
\small
\setlength{\tabcolsep}{4pt}
\renewcommand{\arraystretch}{1.15}
\begin{tabularx}{\textwidth}{@{}>{\raggedright\arraybackslash}p{0.18\textwidth}>{\raggedright\arraybackslash}p{0.30\textwidth}>{\raggedright\arraybackslash}X@{}}
\toprule
Study or method & Inputs & Approach and relation to LENS \\
\midrule
\citet{dimucci2018missing} & Partial interaction network and organism traits & Predicts missing interactions using traits. LENS uses network scores and abundance features. \\
\addlinespace
\citet{nestor2023growth} & Individual growth, phylogeny, and measured interactions & Predicts interaction outcomes using biological characteristics. LENS requires no additional growth or trait measurements. \\
\addlinespace
OneNet \citep{champion2024onenet} & Abundance data and multiple network estimators & Combines estimators through stability experiments. LENS updates a reference ranking using measured interactions. \\
\addlinespace
LENS (this study) & Three network scores, abundance features, and partial interaction measurements & Uses centred ridge calibration with a fallback when labels are insufficient. Measurement budgets are evaluated on fixed test pairs. \\
\bottomrule
\end{tabularx}
\end{table}

The methods compared here differ in how they process abundance data and how they select associations between taxa.
These choices often lead to different inferred networks from the same abundance table \citep{matchado2021network}.
We describe the statistical approach used by each method and distinguish those that provide inputs to LENS from those used for comparison.

SparCC estimates marginal correlations between the logarithms of latent absolute abundances from observed log-ratio variances \citep{friedman2012sparcc}.
Its approximation assumes many taxa and relatively few strong correlations.
This makes it a great choice especially if the network is extremely sparse.
It addresses the constant-sum constraint of relative abundance data by using log ratios to approximate correlations between the underlying absolute abundances.
A high SparCC score can therefore capture direct interaction, shared response, or an indirect relation.
Marginal associations may agree with experimental measurements that include both direct and indirect effects, although this does not guarantee better predictive performance.

SPIEC-EASI begins with a centred log-ratio transformation and estimates a sparse Gaussian graphical model \citep{kurtz2015spieceasi}.
A nonzero precision matrix entry represents conditional dependence after accounting for the remaining taxa.
The method selects sparsity through StARS, which searches for edges that remain stable under subsampling.
This procedure can produce a small graph when the stable conditional structure is sparse, even when an experimental screen contains many supported effects.

PLNNetwork assumes that observed counts arise from Poisson variables whose rates are governed by a latent multivariate Gaussian distribution \citep{chiquet2019pln}.
Zeros in the latent precision matrix define conditional independence.
Variational inference estimates the latent quantities, and a sparse graphical lasso recovers the network.
The model can include sampling offsets and measured covariates, and the latent Gaussian layer permits variation beyond a simple Poisson model.

Poisson neighborhood selection models the counts of each taxon using all remaining taxa as predictors in an $\ell_1$-penalized Poisson regression, then combines the two directional coefficients for each pair into an undirected measure of association \citep{allen2013poisson}.
We fitted these regressions with GLMNet \citep{friedman2010glmnet}.
This approach uses penalized Poisson regression, whose assumption of equal conditional mean and variance may be restrictive for overdispersed microbial counts.
PLNNetwork and Poisson neighborhood selection most likely give different scores even though both operate on counts.

OneNet was developed to reduce dependence on any single network estimator by combining results from several methods, each with different statistical assumptions, into a consensus network \citep{champion2024onenet}.
It fits several Gaussian graphical methods to bootstrap samples, aligns their graph densities, and summarizes their edge selection frequencies.
The resulting score rewards edges that are stable across resamples and methods.
OneNet forms this consensus without experimental interaction outcomes which makes it a prespecified unsupervised comparator in our analysis.
LENS uses measured interactions from the microbial systems being studied.
We use OneNet as the main unsupervised reference because both methods combine multiple network estimators, with their key differences summarized in Table~\ref{tab:related-approaches}.

Evaluation of the accuracy of the inferred networks has heavily relied on simulations.
A comparison of eight correlation methods showed that their ability to recover interactions and avoid false associations varied substantially with the characteristics of the data and the ecological relationships represented in the simulations \citep{weiss2016correlation}.
SPIEC-EASI was assessed on synthetic graphs that varied in topology, sample size, and association strength because a large experimentally validated microbial network was unavailable \citep{kurtz2015spieceasi}.
Later simulation studies found that recovery changed with network density and interaction type, and that specialized compositional methods did not consistently exceed simple correlation measures \citep{hirano2019difficulty}.
Reviews have consequently called for suites of experimental benchmarks because a single reference cannot represent every biological target \citep{rottjers2018hairballs}.
Recent work has supplemented simulation with bootstrap of real abundance tables, treating reproducibility as useful evidence when experimental truth is absent \citep{ghaeli2026benchmark}.
Consistent results across resampled data indicate an estimator’s stability, but do not establish whether its inferred associations agree with experimentally measured biological effects.

Supervised prediction of microbial interactions has followed a separate line of work.
\citet{dimucci2018missing} combined a partially measured interaction network with organism trait vectors to predict missing edges and possible mechanisms.
\citet{nestor2023growth} used phylogeny, monoculture growth, and measured interactions to predict the sign and strength of pair culture effects across carbon sources.
Both approaches require organism traits or growth measurements that describe the taxa directly.
LENS asks whether partial interaction measurements can interpret network scores already obtained from an abundance table.
It uses the unmeasured pairs in the same microbial system as its prediction target and keeps their outcomes hidden throughout fitting.
The broader literature on biological experiment design treats labels as a limited resource.
With active learning, the model chooses a pair because its experimental result is expected to be useful. 
After receiving that result, it updates its predictions and chooses another pair \citep{sverchkov2017active}.
In our experiment, we select training pairs randomly. 
Their labels already exist, but we hide them until they are included in the training budget. 
Test labels remain unavailable throughout training.
Our experiment therefore addresses the question about how much prediction can improve when researchers measure randomly selected pairs.
Table~\ref{tab:related-approaches} compares the inputs and use of experimental measurements in these approaches.

\section{Study design}
\subsection{LENS as a partial measurement procedure}

\begin{figure}[t]
\centering
\includegraphics[width=\textwidth]{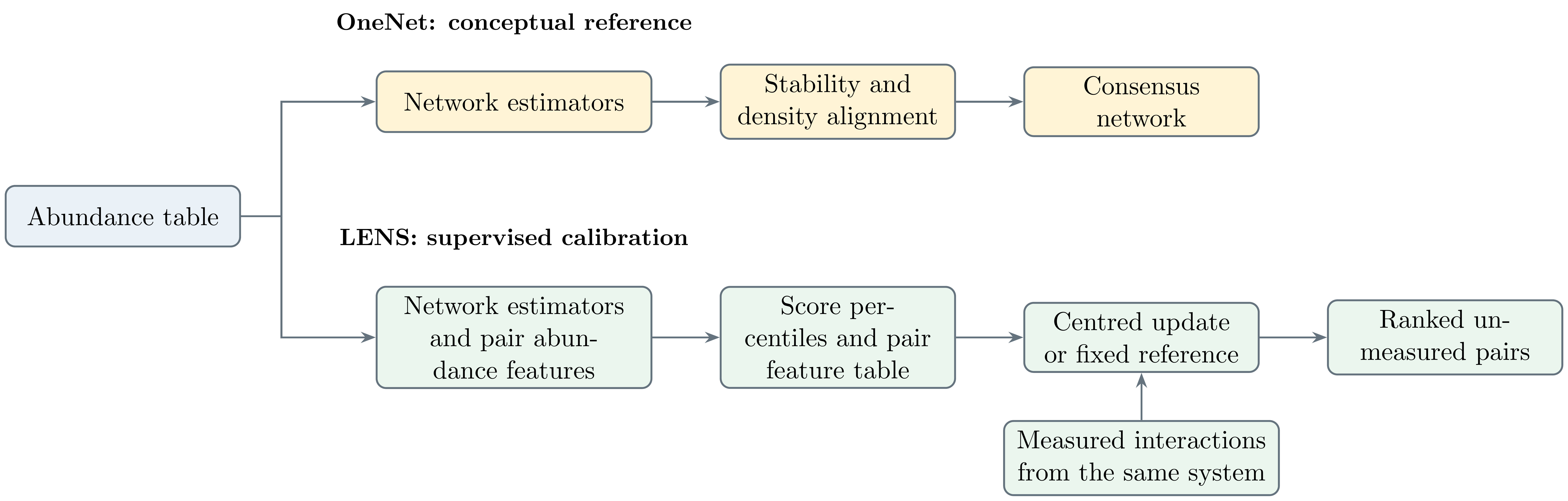}
\caption{Conceptual workflows for OneNet and LENS.}
\label{fig:workflow}
\end{figure}

\Cref{fig:workflow} shows where experimental evidence enters LENS. 
The published OneNet workflow combines several estimators in an unsupervised consensus procedure. 
OneNet provides a single prespecified unsupervised comparison across all systems.
LENS follows several connected stages as follows. 
The abundance table produces three network score percentiles and pair abundance features without interaction outcomes. 
Then, researchers measure a subset of interactions distributed across the available taxa. 
The measured pairs either fit the centred ridge update or trigger the fixed-score fallback when labels are too scarce. 
It shrinks the fitted model toward the equal mean of the three network scores.
Experimental evidence can move the coefficients away from that reference when the data support the change.

\subsection{Distributed pair sampling with a fixed test set}

\begin{figure}[t]
\centering
\includegraphics[width=\textwidth]{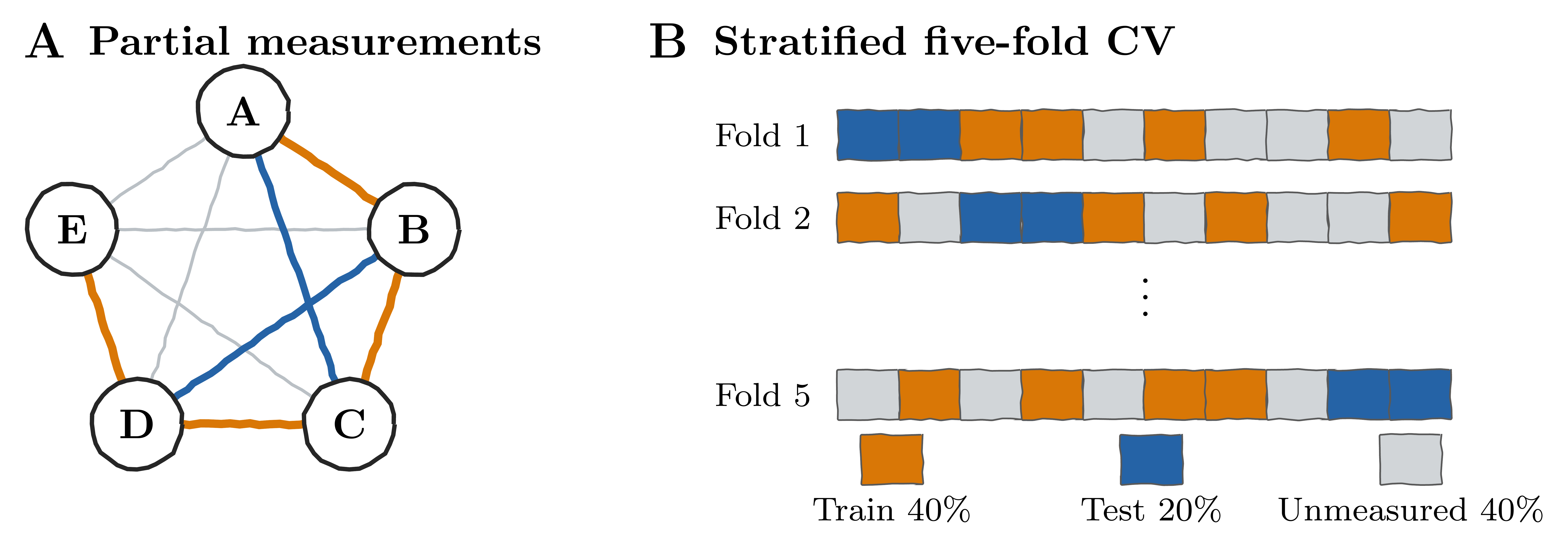}
\caption{Partial interaction measurements and evaluation design.
(A) Example training, test, and unmeasured pairs among five bacterial strains.
(B) Stratified five-fold cross-validation with a 40\% training budget and 20\% reserved for testing in each fold.}
\label{fig:distributed}
\end{figure}

The primary experiment uses stratified five-fold cross-validation, with each taxon pair assigned to one test fold (\cref{fig:distributed}).
Within each fold, training pairs are selected randomly from the remaining four folds.
Training sets expand with the measurement budget, so the pairs selected at 20\% are retained at 40\%, 60\%, and 80\%.
The unsupervised scores and test pairs remain unchanged across budgets, allowing us to assess how additional training labels affect prediction.
Figure~\ref{fig:distributed}A illustrates the 40\% budget using five taxa and their ten possible undirected pairs.
Four pairs provide training labels, two are reserved for testing, and four remain unmeasured.
Figure~\ref{fig:distributed}B shows how the test pairs change across folds, with training pairs selected from the remaining pairs.

\section{Methods}

\subsection{Experimental systems and labels}

We included experimental systems with abundance measurements for identified taxa and interaction outcomes that could be matched to tested taxon pairs.
Pairs were labeled as interactions when they met the criteria defined in the original study and as neutral when they were tested but did not meet those criteria.
Untested pairs were excluded, and the direction of each effect was retained when reported.
The primary analysis used Butyrate assembly \citep{clark2021butyrate}, the Carlstr\"om removal experiment \citep{carlstrom2019}, and the Sch\"afer addition experiment \citep{schafer2022}.
Table~\ref{tab:systems} summarizes the abundance data, tested pairs, interaction-to-neutral ratios, and experimental evidence for each system.

\begin{table}[t]
\centering
\begin{threeparttable}
\caption{Experimental systems used in the primary analysis.}
\label{tab:systems}
\small
\begin{tabularx}{\textwidth}{@{}>{\raggedright\arraybackslash}p{0.24\textwidth}rrr>{\centering\arraybackslash}p{0.16\textwidth}>{\raggedright\arraybackslash}X@{}}
\toprule
System & Samples & Taxa & \shortstack{Tested\\pairs} & \shortstack{Interaction/\\neutral ratio} & Experimental interaction evidence \\
\midrule
Butyrate assembly \citep{clark2021butyrate} & 537 & 26 & 104 & 2.71 & Effects on bacterial abundance during community assembly \\
Carlstr\"om \citep{carlstrom2019} & 48 & 55 & 989 & 0.14 & Changes in bacterial abundance after strain removal \\
Sch\"afer \citep{schafer2022} & 662 & 127 & 1,524 & 0.03 & Changes in bacterial abundance after strain addition \\
\bottomrule
\end{tabularx}
\begin{tablenotes}[flushleft]\footnotesize
\item The interaction/neutral ratio is the number of pairs with an experimentally supported interaction, regardless of sign, divided by the number of tested neutral pairs.
\end{tablenotes}
\end{threeparttable}
\end{table}

\subsection{Abundance preparation and pair features}

We matched taxon identifiers between each abundance matrix and its experimental truth table.
For methods requiring count input, we converted noninteger, nonnegative abundances by rescaling each sample to a total of 10,000 and rounding the resulting values.
This conversion provided an approximate count representation but did not recover the original sequence counts.
A taxon was considered present when its abundance was greater than zero.

LENS combined score percentiles from PLNNetwork, Poisson GLMNet, and SparCC with 11 abundance features for each taxon pair.
The features described individual prevalence, joint detection, similarity in presence patterns, and associations calculated across all samples or only those in which both taxa were observed.
They also included log ratio variance and abundance contrasts.
We computed all features without using experimental interaction labels.

\subsection{Unsupervised estimators}

We fitted PLNNetwork using the Poisson lognormal model and sparse precision estimation implemented in \texttt{PLNmodels} \citep{chiquet2019pln}.
For Poisson neighborhood selection, we fitted a penalized Poisson regression for each taxon using \texttt{glmnet} \citep{allen2013poisson,friedman2010glmnet}.
We ran \texttt{SPIEC-EASI} with a centered log ratio transformation, graphical lasso, and StARS selection over 50 penalty values, with a minimum to maximum penalty ratio of 0.05 \citep{kurtz2015spieceasi}.
\texttt{SparCC} provided estimates of marginal compositional association \citep{friedman2012sparcc}.

We calculated the LENS reference score as the mean of its score percentiles from PLNNetwork, Poisson GLMNet, and SparCC.
For the OneNet comparison, we used 30 resamples and selected penalty values to align network density across estimators, targeting a mean stability of 0.8 \citep{champion2024onenet}.
For each taxon pair, the consensus score was the average of the estimators' selection frequencies across these resamples.
We retained all taxa in the prepared abundance tables and evaluated OneNet and the other methods on the same test pairs.

We fitted and tuned the unsupervised estimators and calculated their scores without using experimental interaction labels.
For methods that returned association strengths, we converted their absolute values to percentiles within each abundance table.
We evaluated each method separately.

\subsection{LENS calibration model}

LENS is a binary classification model that treats experimentally supported interactions as one and tested neutral outcomes as zero.
The prediction procedure combines a fixed reference ranking with a centred ridge update when the training data contain at least three examples of each outcome class.

For pair $i$, the fitted branch produces the interaction score
\begin{equation}
q_i =
\operatorname{logit}^{-1}\left(
\alpha+\mathbf{z}_i^{\mathsf T}\boldsymbol\beta
\right),
\label{eq:calibration-probability}
\end{equation}
where $\mathbf{z}_i$ contains the standardized values of three network score percentiles and 11 abundance features.
LENS uses this score to rank pairs.
Because fitting uses balanced class weights, the scores are not assumed to be calibrated interaction probabilities.

The coefficients minimize the weighted mean logistic loss with a ridge penalty centred on a reference vector:
\begin{equation}
(\widehat\alpha,\widehat{\boldsymbol\beta})
=
\arg\min_{\alpha,\boldsymbol\beta}
\left[
-\frac{1}{\sum_{i\in\mathcal{T}}w_i}
\sum_{i\in\mathcal{T}}w_i
\left\{
Y_i\log q_i+(1-Y_i)\log(1-q_i)
\right\}
+\frac{\lambda}{2}
\left\|\boldsymbol\beta-\boldsymbol\beta_0\right\|_2^2
\right].
\label{eq:centered-ridge}
\end{equation}
Here, $\mathcal{T}$ contains the measured training pairs.
For a training set of size $n$, each observation in class $c$ receives weight $n/(2n_c)$, where $n_c$ is the number of training observations in that class.
The intercept $\alpha$ is unpenalized.

On the original predictor scale, the reference coefficients are
\begin{equation}
\mathbf{b}_0 =
\left(
\tfrac{1}{3},\tfrac{1}{3},\tfrac{1}{3},0,\ldots,0
\right)^{\mathsf T},
\label{eq:ridge-center}
\end{equation}
with the first three entries corresponding to PLNNetwork, Poisson GLMNet, and SparCC.
The remaining entries correspond to the abundance features.
For standardized predictor $j$, the reference coefficient is $\beta_{0j}=\sigma_j b_{0j}$, where $\sigma_j$ is its training scaling factor.
This adjustment preserves the reference ranking after standardization.

Strong regularization moves the coefficients toward the reference vector, recovering its ranking in the limit.
Measured interactions can support different estimator weights and contributions from the abundance features.

We selected $\lambda$ from $\{0.01,0.1,1,10\}$ using mean AUPRC in stratified inner validation with up to three folds.
All observations sharing a pair identifier remained in the same fold, and ties favoured stronger regularization.
Within each fit, we imputed missing predictors using training medians and standardized predictors using training means and scaling factors.

We used PLNNetwork, Poisson GLMNet, and SparCC as a compact reference combining regression, latent variable modelling, and marginal association.
Whenever a training subset contains fewer than three observations of either class, LENS uses that fixed reference score, which is
\begin{equation}
s_i^{\mathrm{fixed}}
=
\frac{
s_{i,\mathrm{PLN}}+
s_{i,\mathrm{GLMNet}}+
s_{i,\mathrm{SparCC}}
}{3}.
\label{eq:fixed-score}
\end{equation}
This rule applies to both the final training subset and the training subsets used during inner validation.

\subsection{Evaluation designs and nested measurement budgets}
\label{sec:measurement-placement-methods}

For distributed sampling, five outer folds partitioned the tested pair identifiers.
We stratified the folds by interaction outcome to maintain similar proportions of supported interactions and neutral pairs.
Each pair identifier occurred in one test fold.
Training pair identifiers were placed in a random order without using outcomes.
Nested samples contained 20\%, 40\%, 60\%, or 80\% of all tested pair identifiers, capped by the four-fold training pool.
At 80\%, every pair outside the test fold was used for training.
Test pairs stayed fixed across budgets within each outer fold.

We also compared distributed and restricted measurements using the same centred ridge LENS model and 20 random taxon partitions per system.
Each partition reserved approximately 40\% of taxa represented in the tested pair table, and the test set contained all tested pairs between two reserved taxa.
Restricted training used pairs among the remaining taxa, while distributed training could use any pair outside the test set, including pairs connecting reserved taxa to other taxa.
All abundance measurements remained available to both designs.

Both designs received the same label budget and identical test pairs within each partition.
The maximum budget was capped by the smallest restricted training pool across the predetermined partitions, giving 13, 275, and 357 measured pairs in Butyrate, Carlstr\"om, and Sch\"afer, respectively.
Test sets and unsupervised scores remained fixed across budgets.
Training data alone supplied imputation, scaling, and penalty selection, using the existing inner validation.
OneNet used no interaction outcomes and was evaluated on the same test pairs.

We generated taxon partitions without using interaction labels and did not replace partitions whose test sets were empty or contained only one outcome class.
One Butyrate partition contained no test pairs and two contained only one outcome class; these were excluded from metric summaries.
Seventeen Butyrate partitions and all 20 partitions in each other system remained evaluable.

\subsection{Network display with experimental effect signs}

We used the Carlstr\"om system to illustrate the interactions selected by LENS and OneNet and their experimentally observed effects.
Before joining the truth and feature tables, we placed the taxon identifiers in each pair in a consistent order.
This matched 86 additional pairs whose identifiers appeared in reverse order across the two tables.
We excluded 160 pairs involving at least one of five taxa absent from the prepared abundance table.
The resulting set contained 989 tested pairs, comprising 105 positive effects, 18 negative effects, and 866 neutral outcomes.

We constructed the display from the binary centred ridge LENS predictions at the 80\% measurement budget, using the same five outer folds as the precision--recall comparison.
Each pair received one prediction from a model fitted without that pair's experimental label.
Within each fold, we multiplied the proportion of supported interactions in the training data by the number of test pairs to determine the number of pairs to display.
LENS and OneNet each selected that number of pairs from the same test fold, using their respective scores.

We combined the selections from the five disjoint test folds into one network for each method.
We coloured the selected connections by their experimentally observed effects whether positive, negative, or neutral.
Neither method predicted effect signs in this analysis.

\section{Results}

We evaluated interaction ranking using average precision, reported as AUPRC, as the primary metric and AUROC as a secondary metric, because AUPRC directly summarizes the precision and recall of supported interactions under class imbalance \citep{saito2015}.
For example, predicting every pair as neutral in Sch\"afer would achieve 97.5\% accuracy while recovering none of the experimentally supported interactions.

The analysis used Butyrate assembly, Carlstr\"om, and Sch\"afer (\cref{tab:systems}).
Each source supplied an abundance table and explicit undirected outcomes for tested pairs.
Butyrate contained substantially more positive outcomes than the two plant systems.
Sch\"afer had the strongest class imbalance, with 38 positive and 1,486 neutral outcomes.

\subsection{Unsupervised estimators differed across systems}

\begin{figure}[!t]
\centering
\includegraphics[width=\textwidth]{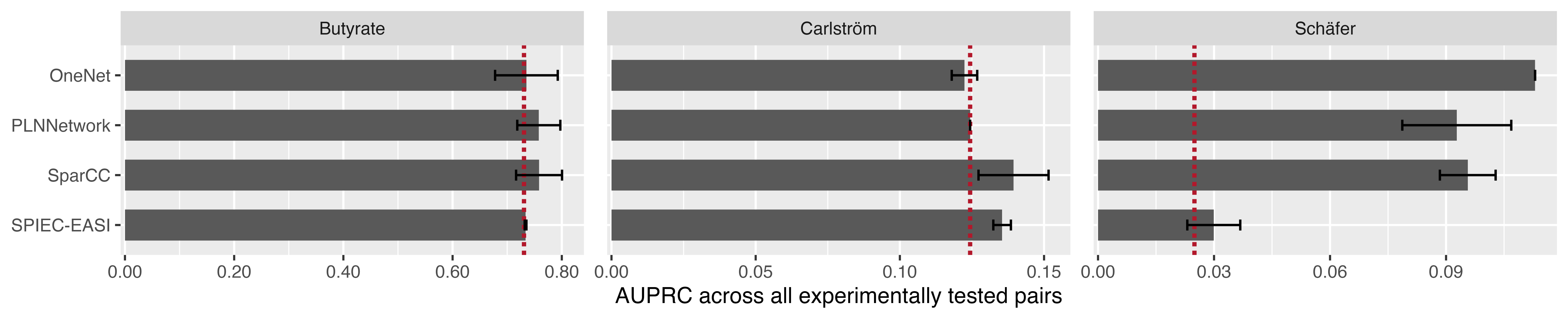}
\caption{AUPRC of unsupervised network estimators across experimentally tested pairs.}
\label{fig:unsupervised-full-auprc}
\end{figure}

The method with the highest mean AUPRC differed across the three experimental systems (\cref{fig:unsupervised-full-auprc}).
No single estimator performed best in every system.

We evaluated PLNNetwork, SparCC, SPIEC-EASI, and OneNet on five resampled abundance tables for every system.
Each resample was formed by sampling abundance observations with replacement, and all methods received the same resampled tables.
The estimators used no experimental interaction labels during fitting or score construction.
We evaluated their predictions against the same tested pairs in every refit (We used the full interaction test pairs for this).

The bars show mean AUPRC, and the capped error bars show one standard deviation across the five refits.
These error bars describe sensitivity to the sampled abundance observations.
For OneNet, each external refit also included its internal resampling procedure.

The red dotted line marks the proportion of experimentally supported interactions among tested pairs, providing a reference for interpreting precision.
The evaluation included 104 tested pairs in Butyrate, 989 in Carlstr\"om, and 1,524 in Sch\"afer.

\subsection{LENS improved ranking at the 80\% budget}

Although access to experimental labels may improve prediction, we evaluated LENS at the 80\% measurement budget to quantify its ranking performance relative to the unsupervised methods.
LENS achieved the highest mean AUPRC among the evaluated methods in all three systems (Table~\ref{tab:lens-onenet-discrimination}).
Mean AUPRC was 0.882 in Butyrate, 0.282 in Carlstr\"om, and 0.429 in Sch\"afer, exceeding OneNet by 0.166, 0.157, and 0.248, respectively.
LENS also achieved the highest mean AUROC, indicating that the improvement extended beyond the precision--recall summary.
These results describe prediction of unmeasured pairs within each system, where experimental labels from other pairs were available for training.

All methods were evaluated on the same five test folds.
Each LENS prediction came from a model fitted without the experimental label of that pair.
The unsupervised estimators used the abundance data without interaction labels.
The comparison therefore measures the benefit of incorporating partial experimental evidence into the ranking.

\begin{figure}[t]
\centering
\includegraphics[width=\textwidth]{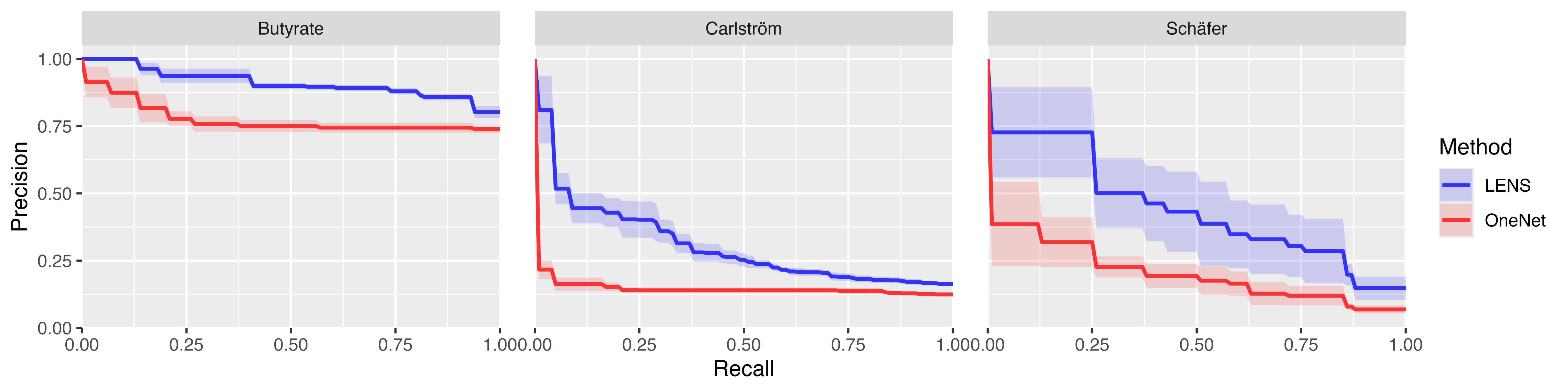}
\caption{Precision--recall curves for LENS and OneNet at the 80\% measurement budget, with ribbons showing mean precision $\pm 1\,\mathrm{SE}$ across five folds.}
\label{fig:final-pr-curves}
\end{figure}

Figure~\ref{fig:final-pr-curves} shows how precision changed as LENS and OneNet recovered increasing proportions of the supported interactions.
The curves complement AUPRC by showing performance across different selection thresholds, including the loss of precision as more pairs are selected.

The proportion of supported interactions differed substantially among systems, at 0.731 in Butyrate, 0.124 in Carlstr\"om, and 0.025 in Sch\"afer.
These differences affect the precision reference and limit direct comparisons of AUPRC across systems.
The results support the use of partial measurements to improve ranking, while leaving accurate identification of individual interactions as a continuing challenge.

\begin{table}[t]
\centering
\caption{Mean AUPRC and AUROC across five test folds for LENS at the 80\% measurement budget and unsupervised methods evaluated on the same pairs.}
\label{tab:lens-onenet-discrimination}
\small
\setlength{\tabcolsep}{2.5pt}
\resizebox{\textwidth}{!}{%
\begin{tabular}{lcccccccccc}
\toprule
System & \multicolumn{5}{c}{AUPRC} & \multicolumn{5}{c}{AUROC} \\
\cmidrule(lr){2-6}\cmidrule(lr){7-11}
& LENS & OneNet & PLNNetwork & SparCC & SPIEC-EASI & LENS & OneNet & PLNNetwork & SparCC & SPIEC-EASI \\
\midrule
Butyrate & \textbf{0.882} & 0.717 & 0.781 & 0.806 & 0.734 & \textbf{0.755} & 0.408 & 0.546 & 0.566 & 0.507 \\
Carlstr\"om & \textbf{0.282} & 0.125 & 0.124 & 0.125 & 0.140 & \textbf{0.705} & 0.468 & 0.500 & 0.453 & 0.504 \\
Sch\"afer & \textbf{0.429} & 0.181 & 0.150 & 0.147 & 0.025 & \textbf{0.941} & 0.846 & 0.632 & 0.891 & 0.499 \\
\bottomrule
\end{tabular}
}
\end{table}

\subsection{LENS outperformed OneNet in AUPRC with just 10 interaction labels}

\begin{figure}[!t]
\centering
\includegraphics[width=\textwidth]{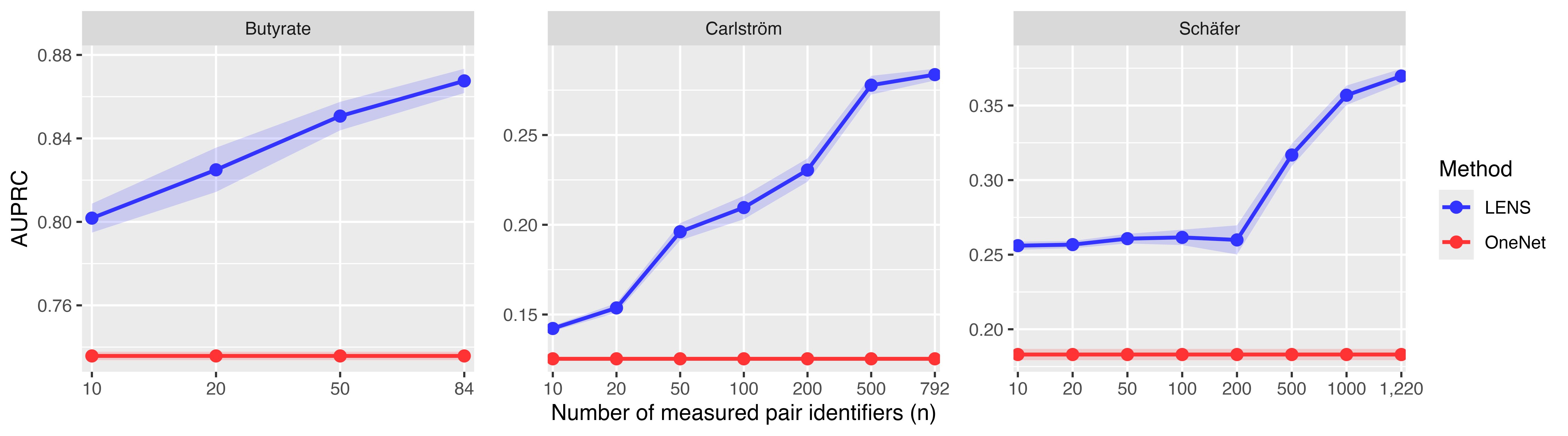}
\caption{Mean AUPRC of LENS and OneNet across measurement budgets, with ribbons showing $\pm 1\,\mathrm{SE}$ across 20 repetitions of stratified five-fold CV.}
\label{fig:absolute-pair-budget}
\end{figure}

Figure~\ref{fig:absolute-pair-budget} shows performance at fixed numbers of measured pairs across 20 repeated partitions into five folds.
Within each fold, the training samples were nested, so each larger budget included the pairs available at smaller budgets.
Pairs were selected with no access to their interaction outcomes, and the test pairs remained fixed across budgets.
The maximum budget included every pair outside the test fold.
OneNet was evaluated on the same test pairs without using experimental interaction labels.
The lines show mean AUPRC, and the ribbons represent one standard error across the repeated partitions.

LENS achieved higher mean AUPRC than OneNet at every evaluated budget in all three systems.
From 10 measured pairs to the maximum budget, mean AUPRC increased from 0.802 to 0.868 in Butyrate and from 0.142 to 0.284 in Carlstr\"om.
The pattern differed in Sch\"afer, where mean AUPRC remained near 0.26 through 200 measured pairs before increasing to 0.317 at 500 pairs and 0.370 at the maximum.
Additional measurements improved ranking to different extents across systems, with limited gains over some portions of the budget range.

\subsection{LENS outperformed OneNet under both distributed and restricted measurement designs in two systems}
\label{sec:measurement-placement}

\begin{figure}[!t]
\centering
\includegraphics[width=\textwidth]{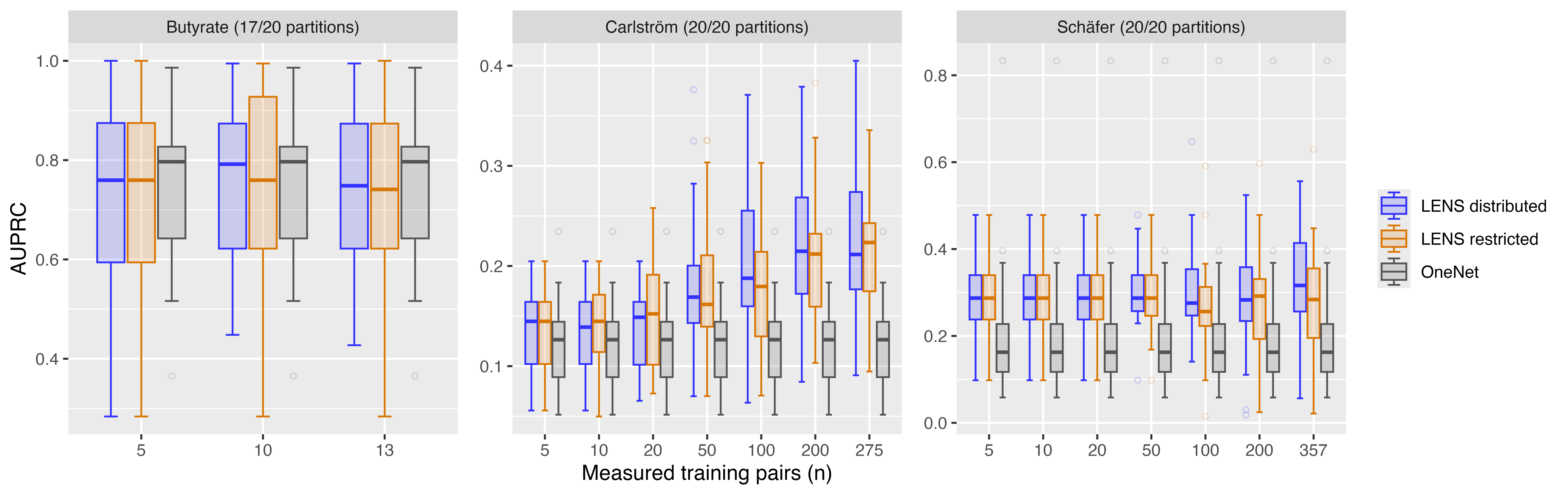}
\caption{AUPRC of distributed LENS, restricted LENS, and OneNet across 20 random taxon partitions}
\label{fig:measurement-placement}
\end{figure}

Both distributed and restricted LENS achieved higher mean AUPRC than OneNet in Carlstr\"om and Sch\"afer at the largest evaluated budgets (Figure~\ref{fig:measurement-placement}).
These comparisons used equal numbers of training labels and identical test pairs, as described in Section~\ref{sec:measurement-placement-methods}.
Distributed measurements gave higher mean performance than restricted measurements at these budgets, although the advantage varied across partitions and was less consistent in Carlstr\"om.
The results suggest that broader measurement coverage can help, while supporting restricted measurements as a useful option in some systems.

In Carlstr\"om, both measurement designs outperformed OneNet in every partition at the maximum training budget.
Restricted LENS provided useful rankings relative to OneNet even when neither taxon in a test pair had measured interactions available for training.
In Sch\"afer, both designs also outperformed OneNet on average, with higher mean performance under distributed measurements.
This pattern supports broader measurement coverage as a promising option.

Neither design outperformed OneNet on average in Butyrate at the maximum budget.
The restricted training pool limited the comparison to 13 measured pairs.
This shortage of training labels, together with the limited test coverage, may explain the absence of an advantage over OneNet.
OneNet may also already capture useful ranking information in this system.

\subsection{LENS recovered more experimental interactions in Carlstr\"om}

\begin{figure}[!t]
\centering
\includegraphics[width=\textwidth]{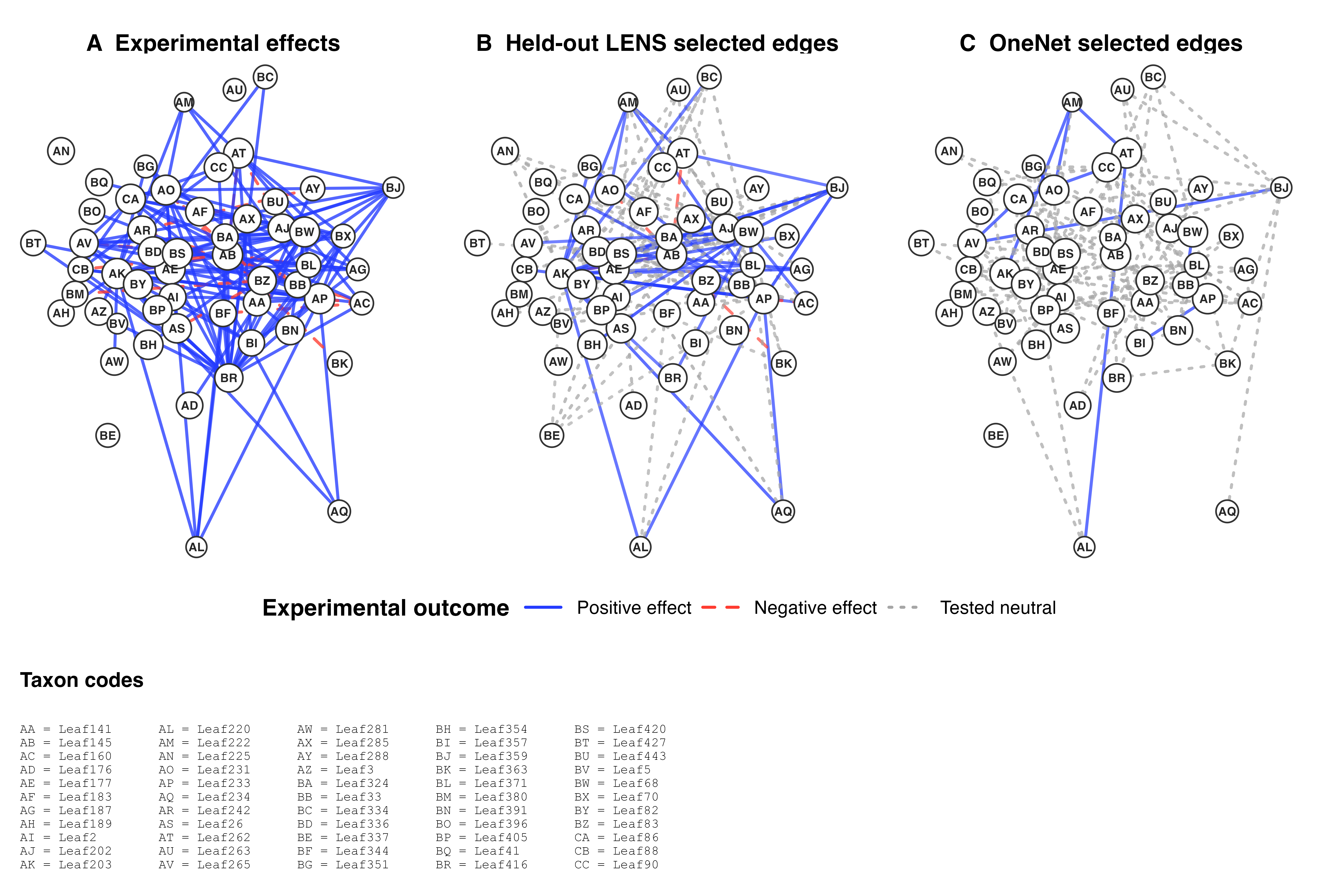}
\caption{Experimental effects and equal edge selections from binary LENS and OneNet in Carlstr\"om at the 80\% budget.
Networks combine selections from five test folds; edge colors indicate experimental outcomes, not predicted signs.}
\label{fig:carlstrom-signed-network}
\end{figure}

Figure~\ref{fig:carlstrom-signed-network} compares the 123 experimentally supported interactions with the pairs selected from the LENS and OneNet rankings.
At the 80\% measurement budget, each method selected 25 pairs per test fold, giving 125 pairs in total, with the common selection count determined by the interaction frequency in the corresponding LENS training data.
LENS recovered 40 supported interactions, comprising 35 positive and five negative effects.
Its precision was 0.320 and recall was 0.325.
OneNet recovered 11 supported interactions, comprising ten positive and one negative effect, with precision of 0.088 and recall of 0.089.

At the same selection count, LENS recovered more supported interactions than OneNet.
The display uses predictions from the same binary LENS model evaluated in the preceding comparisons.
The colours describe experimentally observed effects; neither method predicted their signs.

\section{Discussion}

Partial experimental measurements improved interaction ranking within the microbial systems examined.
LENS retained a fixed reference ranking when either outcome class contained fewer than three measured pairs and fitted a centred update otherwise.
Within each outer fold, the test pairs remained fixed as the measurement budget increased.
Mean AUPRC increased across the evaluated budget range in Butyrate and Carlstr\"om, while Sch\"afer showed little improvement through 200 measured pairs before improving at larger budgets.
These patterns suggest that the value of additional measurements depends on both the available interaction evidence and the predictive information in the abundance data.
The total number of measured pairs alone does not describe how much information is available when supported interactions are rare.

The reference ranking and centred penalty allow LENS to incorporate experimental evidence while retaining information from the unsupervised estimators.
The equal mean provides a ranking when labels are scarce, and the penalty shrinks fitted coefficients toward that reference.
The fitted update can change the contribution of each estimator and incorporate pair abundance features.

LENS addresses a practical limitation whereby abundance measurements are available but researchers can test only some interactions among the observed taxa.
Related supervised approaches use organism traits or previous interaction measurements to predict experimental outcomes \citep{dimucci2018missing,nestor2023growth}.
LENS instead uses measured interactions to interpret network estimates and pair abundance features from the same system.
The results support this use of partial measurements, although a further study would be needed to quantify any reduction in laboratory effort or cost.

Distributed measurements gave higher mean AUPRC at the largest budgets in Carlstr\"om and Sch\"afer, although the advantage over restricted measurements varied across partitions.
Active learning could extend this comparison by selecting experiments according to their expected information or cost \citep{sverchkov2017active}.
Our random sampling procedure provides a reference for evaluating such strategies but does not identify which pairs should be measured next.

The unsupervised comparisons show why adapting network evidence to experimental outcomes may be useful.
Performance varied across systems, consistent with earlier studies showing that estimator choice affects inferred associations and network properties \citep{weiss2016correlation,rottjers2018hairballs}.
OneNet combines estimators without experimental interaction labels \citep{champion2024onenet}, whereas LENS uses partial measurements to update its reference ranking.
In the Carlstr\"om display, LENS recovered 40 supported interactions among 125 selected pairs, compared with 11 for OneNet.
This comparison used identical test pairs and equal selection counts.
It demonstrates improved recovery at that selection count which was determined by the training data.
However, it does not establish that LENS independently estimates the correct network density.

\section{Limitations}

The study includes three microbial systems whose experiments measured effects during community assembly, strain removal, and strain addition.
These experiments capture different biological responses.
Our findings describe performance in these systems and provide limited evidence about how LENS would perform in other microbial communities or experimental systems.

The validation design reserves pairs within each system.
Pairs share taxa, abundance observations, laboratory procedures, and definitions of experimental outcomes.
Although each test pair's label is excluded from model fitting, the five folds do not constitute independent biological experiments, and their training sets overlap.
Variation across folds and repeated partitions describes sensitivity to the allocation of measured and test pairs.
The reported standard errors should therefore be interpreted as descriptive summaries of the repeated evaluations.

The experimental labels also constrain interpretation.
We excluded untested pairs and distinguished tested neutral outcomes from missing observations.
A neutral label indicates that the experiment did not detect an effect under its stated criteria and conditions. 
However, it does not establish the absence of interaction under other conditions.
The primary binary target combined positive and negative effects into a single interaction class.
The Carlstr\"om network display annotated selected pairs with their experimental signs, but neither LENS nor OneNet predicted those signs.
Only 18 negative effects were available in that scoring set, limiting the evidence for a future analysis of sign prediction.

The abundance sources differed in measurement scale.
Two systems supplied integer amplicon counts, while Butyrate supplied proportions.
For methods requiring integer input, we rescaled the Butyrate observations and rounded them to approximate counts.
This conversion provides compatible numerical input but does not reconstruct sequencing counts or establish that count model assumptions hold.

The network display compared LENS and OneNet at an equal selection count derived from the training interaction frequency.
It assessed which method recovered more supported interactions at that count.
It did not test whether either method independently recovered the number of interactions in the experimental network.
An application would require a selection rule fixed before the remaining experimental outcomes are revealed.
Moreover, because evaluation was restricted to tested pairs, the study does not establish recovery of network density across all possible taxon pairs.

\section{Conclusion and Future work}

A further evaluation would test whether LENS helps researchers choose useful experiments when their outcomes are still unknown.
Researchers could first measure a sample of pairs distributed across the available taxa, fit LENS, and then test pairs selected from its ranking.
Comparison with random pair selection under the same experimental conditions and with the same number of tested pairs would show whether LENS identifies more supported interactions.
Recording laboratory time, materials, and unsuccessful experiments would also allow a direct assessment of cost.

Adaptive pair selection could extend this approach.
Random sampling may allocate measurements to pairs that provide similar information, while leaving some taxa poorly represented.
Active learning methods use predictive uncertainty, disagreement among models, or experimental cost to guide measurement selection \citep{sverchkov2017active}.
For LENS, candidate strategies could prioritize taxa with few measured interactions or pairs whose network estimates disagree.
The selection strategy should be specified before evaluation, and a reserved set of experimental outcomes should remain unavailable throughout model updating.
Comparison with random sampling at the same measurement budget would establish whether the selection strategy provides an additional benefit.

Further work should examine the choice of network estimators and abundance features.
Comparisons with the fixed reference ranking, models using only network scores, and alternative estimator combinations would clarify which components contribute to performance.
Probability calibration also requires evaluation before LENS scores can guide decisions that depend on the estimated chance of interaction.
Network selection rules should be assessed through both the number of predicted interactions and the accuracy of the selected pairs.

Additional experimental systems would permit a broader assessment of transfer.
Repeated studies involving similar taxa under different media or host conditions would help distinguish changes associated with organism composition from those associated with experimental conditions.
With sufficient independent studies, a hierarchical model could share information across systems while allowing estimator weights to vary among experiments.

Predicting effect signs and directions would also require a separate extension.
Genome traits, metabolic features, monoculture growth, and features describing the source and recipient organisms are possible predictors of facilitation and inhibition.
Such an analysis should retain $A\rightarrow B$ and $B\rightarrow A$ as separate outcomes while assigning both directions of a pair to the same validation fold.

LENS improved the ranking of unmeasured interactions relative to OneNet in three microbial systems using experimental labels sampled across the available taxa.
The method combines a fixed reference ranking with a centred supervised update and retains the reference when either outcome class has too few measured pairs.
Evaluation on fixed test pairs showed how ranking performance changed as more experimental labels became available.
These findings support further investigation of partial interaction screens as a way to prioritize experiments using existing abundance data.

\section*{Data and code availability}

The analysis scripts, processed pair features, provenance records, and result tables are maintained at \url{https://github.com/EngineerDanny/lens}.
Source data are identified in the provenance records and remain subject to their original licences.

\section*{Declaration of competing interests}
The author declares no competing interests.

\section*{Submission declaration}
This manuscript is not under consideration for publication elsewhere.

\section*{Funding}
This research did not receive any specific grant from funding agencies.

\section*{Declaration of generative AI and AI-assisted technologies in the manuscript preparation process}
Generative AI tools assisted with manuscript preparation and computational code.
The author directed the study, reviewed the outputs, and takes responsibility for the final content.

\section*{Acknowledgments}

The author thanks the investigators who released the abundance and interaction data used in this study.

\bibliographystyle{elsarticle-harv}
\bibliography{references}

\end{document}